\documentclass[11pt]{article}
\usepackage[T1]{fontenc}
\usepackage[utf8]{inputenc}
\usepackage{lmodern}
\usepackage[margin=1in]{geometry}
\usepackage{amsmath,amssymb,graphicx,booktabs,longtable,microtype}
\usepackage[font=small,labelfont=bf]{caption}
\usepackage[round,authoryear]{natbib}
\usepackage[colorlinks=true,allcolors=blue]{hyperref}
\newcommand{\rh}{r_h}
\newcommand{\Rg}{R_{\rm gal}}
\newcommand{\euclid}{\textit{Euclid}}
\newcommand{\arcsec}{\ensuremath{''}}
\newcommand{\doi}[1]{\href{https://doi.org/#1}{doi:#1}}
\title{\bfseries \euclid\ and Hubble Recover the Missing Size Gradient of Globular Clusters in Fornax}
\author{Sayantan Bhattacharya\thanks{\href{mailto:sayantan.bhattacharya@tifr.res.in}{sayantan.bhattacharya@tifr.res.in}; ORCID: \href{https://orcid.org/0000-0001-8572-8241}{0000-0001-8572-8241}} \and Sudip Bhattacharyya\thanks{\href{mailto:sudip@tifr.res.in}{sudip@tifr.res.in}; ORCID: \href{https://orcid.org/0000-0002-6351-5808}{0000-0002-6351-5808}}}
\date{\small Department of Astronomy and Astrophysics, Tata Institute of Fundamental Research,\\ 1 Homi Bhabha Road, Colaba, Mumbai 400005, India}

\begin{document}
\maketitle

\begin{abstract}
\noindent Tides should make globular clusters (GCs) larger farther from the center of their galaxy, as in the Milky Way. The standard Hubble catalog of the Fornax galaxy cluster shows almost no such trend. We show that a measurement error hid it. We re-measured more than 8300 GCs in 71 galaxies of the Fornax and Virgo galaxy clusters from the original Hubble exposures, with the point-spread function corrected and tested on real stars. The half-light radius of GCs grows with projected radius as $\rh\propto\Rg^{0.15}$ (the index is 0.13--0.19 for other GC models), twice as steeply as in the catalogs and with the same slope in both galaxy clusters. The catalogs overestimate the GC sizes by about 0.4\,pc near galaxy centers, just where GCs are the smallest. New \euclid\ images of 1879 of the Fornax GCs confirm the trend independently, and near galaxy centers their sizes agree with our Hubble sizes. Fornax is therefore not an exception, and the tide of the host galaxy can explain GC sizes in both environments. The gradient also makes inner GCs denser. At fixed mass, their stars should meet more than twice as often as those in GCs ten times farther out, which favors the formation of X-ray binaries and may favor black hole mergers. This work demonstrates that \euclid\ can measure the size gradient of GCs at 20\,Mpc. \euclid\ can now follow it far beyond the Hubble fields, provided that its sizes are not calibrated on the published catalogs.

\end{abstract}

\section{Introduction} \label{sec:intro}

A globular cluster (GC) expands as its stars exchange energy, until the tidal field of its galaxy stops it \citep{Gieles2011,Madrid2012}. GCs deep in a galaxy should therefore be small, and those far out should be large. The Milky Way follows this rule, with half-light radius $\rh\propto R_{\rm gc}^{0.5}$ in three dimensions \citep{vandenBergh1991}. Size also controls how many compact binaries a GC makes. The stellar encounter rate scales as $\Gamma_h\propto M^{1.5}\rh^{-2.5}$ for GCs of similar structure \citep{Verbunt1987,Pooley2003}, and the number of low-mass X-ray binaries (LMXBs) per GC in Virgo scales as $\rh^{-2.2}$ \citep{Sivakoff2007}. In models, denser GCs also produce more black hole mergers, which are sources of gravitational waves \citep{Hong2018,Antonini2020}.

Early-type galaxies seem to break the rule. The reference samples are the \textit{Hubble Space Telescope} (HST) surveys of the Virgo and Fornax galaxy clusters \citep{Jordan2005,Jordan2007}, whose catalogs are widely used. With $b\equiv{\rm d}\log\rh/{\rm d}\log\Rg$ and $\Rg$ the projected radius, they gave $b=0.07\pm0.01$ for blue GCs in Virgo \citep{Jordan2005} and only $0.029\pm0.016$ in Fornax \citep{Masters2010}. The Milky Way seen in projection would give about 0.3 \citep{Jordan2005}. This contrast has been taken to reflect the type of the galaxy or its environment \citep{Masters2010}. Studies of most individual giant ellipticals, however, find $b\approx0.1$--0.2 \citep{Harris2009,Webb2016}.

We began by measuring GC sizes in Fornax with \euclid. They disagreed with the HST catalog in a way that depended on radius. To find out which was right, we returned to the original HST exposures of both surveys. The question is timely: \euclid\ Data Release~1 (DR1) now covers whole galaxies, and any comparison of its GC sizes with these catalogs will meet the same disagreement.

We test the measurements on stars, on artificial GCs and with \euclid\ (Section~\ref{sec:data}). With corrected sizes, GCs grow outward with the same slope in Fornax and Virgo (Section~\ref{sec:results}). We then show that the catalog sizes are too large near galaxy centers (Section~\ref{sec:bias}) and discuss what the gradient means for galactic tides, X-ray binaries and gravitational-wave sources (Section~\ref{sec:disc}).

\begin{figure}[tb]
\centering
\includegraphics[width=\textwidth]{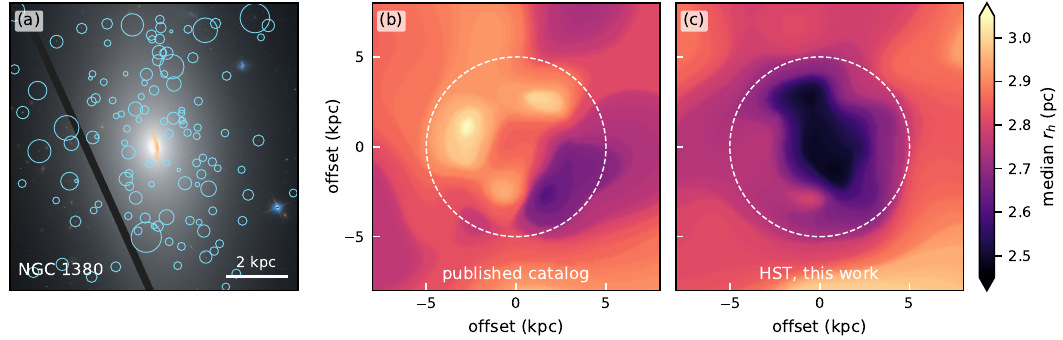}
\caption{Compact GCs sit at the centers of the Fornax galaxies, and the published catalog misses them. (a) NGC~1380 in F475W and F850LP, with north up and east to the left. Circles mark the globular clusters we measured; the circle radius is 60 times the half-light radius. The dark band is the gap between the detectors. (b) Median half-light radius around the galaxy center from the published catalog, for 2684 GCs stacked from 37 Fornax galaxies. (c) The same GCs with our HST sizes. GCs within about 3\,kpc are smaller than those outside, which the catalog does not show. The dashed circle marks 5\,kpc. The maps are smoothed over 0.9\,kpc or more; the irregular structure in them is mostly noise. See Section~\ref{sec:results}.}
\label{fig:image}
\end{figure}

\section{Two independent measurements} \label{sec:data}

\textit{Hubble.} We take GC candidates from the published catalogs \citep{Jordan2009,Jordan2015}, with GC probability $p_{\rm GC}\geq0.9$ and $\Rg>5\arcsec$. In Fornax we use 38 of 43 galaxies; the other five are dwarfs whose astrometry cannot be tied to Gaia. In Virgo we use the 33 galaxies with at least 40 such GCs at $z_{850}<23$, the limit we adopt throughout. This leaves 2788 GCs in Fornax and 5538 in Virgo. Each has two long F850LP exposures (565 or 560\,s; programs GO-10217 and GO-9401). We fit \citet{King1962} models with concentration $c=30$ directly to the individual exposures, not to drizzled images. The models are convolved with an empirical point-spread function (PSF) that varies across the detector \citep{Anderson2006}, corrected as described below. The fit has a free local background and uses a window of half-width 0.35\arcsec.

\textit{Euclid.} In 17 Fornax galaxies we fit the same models to 1879 of these GCs in the VIS images of \euclid\ DR1 \citep{EuclidDR1,Mellier2025,Aussel2026,McCracken2026,Tereno2026}. The PSF comes from about 200 stars in each survey tile \citep{Anderson2000}, and the window is 0.6\arcsec, because the \euclid\ PSF is broader. We adopt distances of 20.0 and 16.5\,Mpc for Fornax and Virgo \citep{Blakeslee2009}, so 1\arcsec\ is 97 and 80\,pc.

\textit{Validation.} A GC at these distances is barely wider than the PSF, so the PSF decides the result. We tested it on 241 Gaia stars in the same exposures. The library PSF is slightly too broad, and would make a typical GC (0.028\arcsec) appear $0.0027\pm0.0003$\arcsec\ too small in Fornax and $0.0045\pm0.0001$\arcsec\ in Virgo. We therefore corrected the PSF of each survey with these stars, and tested the correction only on stars in galaxies that were not used to build it. The remaining size error is $-0.0001\pm0.0003$\arcsec\ in Fornax and $-0.0003\pm0.0001$\arcsec\ in Virgo, with no significant trend with $\Rg$. As a separate test, we selected foreground stars in M87 by their motion between 2003 and 2006, without using their size, and dropped one clearly extended object. The other eleven, five of them within 65\arcsec\ of the center, give a median error of $+0.0005\pm0.0006$\arcsec\ with the corrected PSF and $-0.0036\pm0.0005$\arcsec\ without the correction. Close to the centers, where galaxy light is bright, we tested the fitting method with 6502 artificial GCs placed next to real ones; the median error is at most 0.0005\arcsec\ at all $\Rg$. \euclid\ gives a separate check of the inner sizes (Section~\ref{sec:results}).

\section{Globular clusters are larger farther out} \label{sec:results}

\begin{figure}[tb]
\centering
\includegraphics[width=\textwidth]{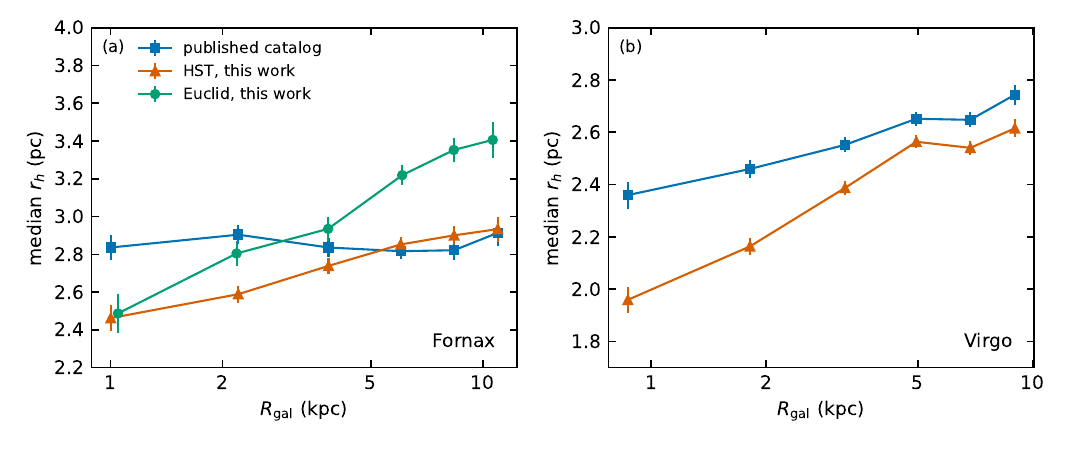}
\caption{Globular clusters are larger farther from the center of their galaxy. The published Fornax catalog misses this trend, and the Virgo catalog weakens it. Median $\rh$ of GCs with $z_{850}<23$ in (a) Fornax and (b) Virgo, from the published catalogs (squares), our HST measurement (triangles) and \euclid\ (circles). The published sizes are too large near the center and agree with our HST sizes farther out. \euclid\ and HST agree in the inner galaxy; \euclid\ sizes are larger beyond about 5\,kpc, partly because of the wider fitting window. See Section~\ref{sec:results}.}
\label{fig:gradient}
\end{figure}

\begin{table}[tb]
\centering
\caption{Mean slope $b={\rm d}\log\rh/{\rm d}\log\Rg$, and slope of the size ratio HST/catalog (Sections~\ref{sec:results} and \ref{sec:bias}).}\label{tab:slopes}
\footnotesize\setlength{\tabcolsep}{3.5pt}
\begin{tabular}{lccccccc}
\toprule
 &  & \multicolumn{3}{c}{Size gradient $b$} & \multicolumn{3}{c}{Slope of ratio HST/catalog} \\
\cmidrule(lr){3-5}\cmidrule(lr){6-8}
 Sample & $N$ & Catalog & HST & \euclid & Direct & No offset & $>30\arcsec$ \\
\midrule
Fornax & 15 & $0.057\pm0.011$ & $0.144\pm0.014$ & $0.164\pm0.030$ (9) & $0.085\pm0.006$ & $0.080\pm0.007$ & $0.052\pm0.009$ (11) \\
Virgo & 28 & $0.082\pm0.010$ & $0.152\pm0.012$ & $\cdots$ & $0.069\pm0.005$ & $0.060\pm0.004$ & $0.032\pm0.005$ (21) \\
Both & 43 & $0.073\pm0.008$ & $0.149\pm0.009$ & $\cdots$ & $0.074\pm0.004$ & $0.066\pm0.004$ & $0.038\pm0.005$ (32) \\
\bottomrule
\end{tabular}

\smallskip
\begin{minipage}{\textwidth}\footnotesize Inverse-variance weighted means over $N$ galaxies with at least 40 GCs at $z_{850}<23$, with errors scaled by $\sqrt{\chi^2/\nu}$. Numbers in parentheses give the number of galaxies where it differs from $N$. Catalog sizes are $z$-band values. HST and \euclid\ sizes are from this work. For ``No offset,'' the median size difference of each galaxy is subtracted first, so that only a radial error remains; the last column repeats this for $\Rg>30\arcsec$. Individual galaxies are listed in Appendix~\ref{sec:app}.\end{minipage}
\end{table}

Figures~\ref{fig:image} and \ref{fig:gradient} show the result. We fit $b$ in each galaxy with at least 40 GCs. We leave out five galaxies whose GCs belong mostly to a giant neighbor, as the original studies did \citep{Jordan2005,Masters2010}; their slopes lie between $-0.12$ and $+0.02$, as expected when the distance is measured from the wrong galaxy. The mean slope of the other 43 is $b=0.149\pm0.009$. It is positive in every one of them, and by more than $3\sigma$ in 26 (Table~\ref{tab:slopes}). With the five included, it is $0.138\pm0.011$. Other model concentrations ($c=10$, 100, or the best of the three for each GC) and windows (0.2\arcsec\ and 0.6\arcsec) give 0.13--0.19, again positive in all 43. This range, and not the statistical error, is the real uncertainty of the slope.

\textit{Fornax and Virgo agree,} with $b=0.144\pm0.014$ and $0.152\pm0.012$. The slope varies little between galaxies (intrinsic scatter 0.03--0.05) and does not depend on the number of GCs, a proxy for galaxy mass. Red and blue GCs give the same slope ($0.132\pm0.024$ and $0.133\pm0.017$ in Fornax, $0.158\pm0.017$ and $0.139\pm0.015$ in Virgo), so a changing mix of populations is not the cause. Brighter GCs ($z_{850}<22$) and a stricter selection ($p_{\rm GC}>0.99$) change the mean slopes by at most 0.01.

\textit{\euclid\ confirms the trend} with a different telescope, detector and PSF: $b=0.164\pm0.030$, positive in all nine galaxies with enough GCs. In the same 0.6\arcsec\ window, HST gives $0.154\pm0.020$ for the same GCs. Within 15\arcsec\ of the galaxy centers, where the catalog matters most, \euclid\ and HST sizes of GCs with $z_{850}<22$ agree to $0.0004\pm0.0010$\arcsec. Farther out \euclid\ sizes are larger by about 0.003\arcsec. The \euclid/HST size ratio therefore rises weakly with radius ($0.031\pm0.018$), mostly because of two galaxies, FCC~47 and FCC~83, and the median difference ranges from $-0.012$ to $+0.006\arcsec$ between fields. We attribute this to the \euclid\ PSF, which differs between survey tiles, and base our slope on HST.

\textit{The trend is strongest within 5\,kpc.} Inside 60\arcsec\ the slope is $0.155\pm0.018$ in Fornax and $0.171\pm0.019$ in Virgo. Beyond it, the slope is $0.10\pm0.07$ and $0.07\pm0.03$. \citet{Puzia2014} found a similar flattening in NGC~1399, at about 10\,kpc.

\section{Why the gradient was missed} \label{sec:bias}

\begin{figure}[tb]
\centering
\includegraphics[width=\textwidth]{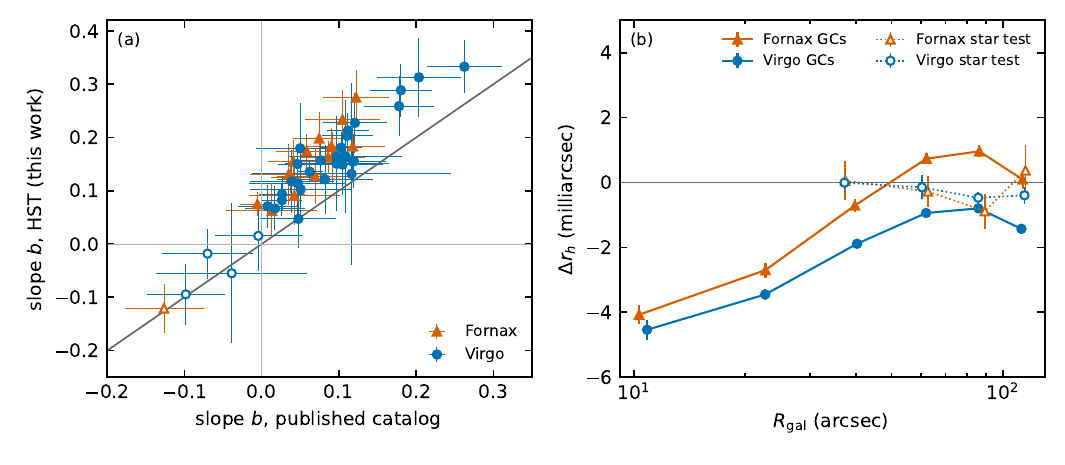}
\caption{The catalog size error changes with radius. (a) Slope from our HST sizes against the slope from the catalog sizes, for each galaxy. Nearly all lie above the line of equality, so the catalogs underestimate the gradient. The five open symbols are galaxies dominated by the GCs of a giant neighbor. (b) Median difference between our HST size and the catalog size against $\Rg$ (filled symbols). The catalog sizes are too large near the center in both galaxy clusters. Real stars, fitted with a PSF built from other galaxies, show the error that remains in our sizes (open symbols). It is much smaller and does not follow the same trend. See Section~\ref{sec:bias}.}
\label{fig:bias}
\end{figure}

Comparing the same GCs removes the intrinsic spread in size. The ratio of our size to the catalog size rises outward in all 15 Fornax galaxies and in 27 of 28 in Virgo (Figure~\ref{fig:bias}a). A constant offset could also change a logarithmic slope, so we subtracted the median offset of each galaxy and repeated the test. Most of the effect remains (Table~\ref{tab:slopes}).

The error is therefore radial, and it has the same form in both surveys (Figure~\ref{fig:bias}b). Within 15\arcsec\ of the center, the catalog sizes are too large by 0.0041\arcsec\ in Fornax and 0.0045\arcsec\ in Virgo, or about 0.4\,pc for GCs whose true radius there is 2--2.5\,pc. The difference shrinks outward, and beyond 50\arcsec\ it is below 0.0015\arcsec. There the catalog and our sizes give similar gradients. In Fornax the inner error is as large as the real trend, and hides it; in Virgo the real trend is partly visible, and the catalog recovers about half of the slope.

The choice of model does not explain this. For every concentration and window above, the slope of the size ratio with offsets removed is positive at $5\sigma$ or more in each galaxy cluster (0.06--0.11 in Fornax, 0.03--0.10 in Virgo), and also when we use only GCs beyond 20\arcsec. With a window of 0.2\arcsec, the starting value used for the catalog, our mean slope is still $0.129\pm0.008$. The absolute size scale matters little: if we shift our sizes to the catalog zero point, the slope is $0.143\pm0.008$. Two differences remain. The catalog fits have no free local background, because the galaxy light was subtracted beforehand, and they use a different PSF \citep{Jordan2005}. Galaxy light left behind near the center would inflate GC sizes there, and only there. This is our preferred explanation, but we have not proven it.

The catalog slopes in Table~\ref{tab:slopes} are $z$-band values, because our images are in that band. The published slopes average the $g$ and $z$ bands. Doing the same, we find $0.035\pm0.011$ in Fornax and $0.064\pm0.010$ in Virgo, consistent with the published values.

Earlier work gives a mixed picture. In NGC~1399, \citet{Puzia2014} found that the Fornax catalog overestimates the sizes of GCs with $\rh\lesssim2$\,pc, and attributed this to the size measurement itself. Small GCs are more common near the center, but this does not explain our result: at fixed GC size, the difference between our sizes and the catalog still grows by $0.0050\pm0.0004$\arcsec\ per factor of ten in $\Rg$ in Fornax and $0.0036\pm0.0002$\arcsec\ in Virgo, and it remains for every model and window. In M87, deeper images measured with the same code as the catalog agree with the catalog \citep{Peng2009}, and \citet{Madrid2009} found nearly constant sizes inside 5\,kpc and an increase only beyond.

\textit{A test in M87.} We therefore measured M87 again on 12 exposures from that deeper program (GO-10543), taken three years later in two other filters, F606W and F814W. For the 1000 GCs measured in all data sets, the slope is $0.114\pm0.016$ and $0.117\pm0.019$ in the two filters, against $0.117\pm0.019$ in our F850LP sizes and $0.061\pm0.019$ in the catalog. Inside 5\,kpc both new filters give $0.11\pm0.03$, where the catalog gives $0.00\pm0.03$. Within 15\arcsec\ of the center, the catalog sizes exceed the new ones by $0.004\pm0.002$\arcsec, as they do ours. The filters, detector positions and PSFs all differ, so our PSF does not create the gradient; the fitting code is the same. Most of the inner rise lies within about 2\,kpc, where only 10\% of the GCs are, which may be why it was not noticed before.

\section{What it means} \label{sec:disc}

\textit{Tides.} Fornax is not an exception. Its GCs grow outward as those in Virgo do, although Virgo is a much more massive galaxy cluster. With no dependence on the richness of the GC system either, this is what we expect if the tide of the host galaxy, and not the environment, sets the relation. The slope is still below the 0.4--0.5 expected in projection for GCs that fill their tidal limit \citep{Webb2016}. In M87 and NGC~1399, GCs on more radial orbits that fill less of their tidal limit farther out can explain such a shallow slope \citep{Webb2016}. Models of GC evolution in early-type galaxies should now be compared with $b\approx0.15$, and not with a slope near zero.

\textit{X-ray binaries.} At fixed mass, $b=0.149$ lowers $\Gamma_h$ by a factor of 2.4 (2.1--2.9 for the range of models) for every factor of ten in $\Rg$; the published Fornax slope gives only 1.2. With LMXB number scaling as $\rh^{-2.2}$, an inner GC should host about twice as many LMXBs as a GC of the same mass and color ten times farther out. This would contribute to reports that LMXBs prefer GCs near galaxy centers \citep{Kim2006} and are rarer in red intracluster ones \citep{Riccio2022}. A factor of two is also modest enough to be missed in small samples, and other studies found little or no radial trend \citep{Kundu2007,Sivakoff2007}. The $\rh^{-2.2}$ scaling itself rests on Virgo catalog sizes \citep{Sivakoff2007}, which are too large exactly where LMXBs are most common. We measure it again with the corrected sizes in a companion paper (S.~Bhattacharya \& S.~Bhattacharyya, in preparation). There we find that inner GCs do host more LMXBs, and that no radial trend remains once GC size is taken into account.

\textit{Gravitational waves.} GCs are likely sites of merging black hole binaries \citep{Rodriguez2016,Chatterjee2017}. In models, the number of mergers per GC of a given initial mass scales with the initial half-mass radius as about $r^{-0.7}$ to $r^{-1}$ \citep{Hong2018,Antonini2020}. If present sizes follow the initial ones, $b=0.149$ means that an inner GC produces 25\%--40\% more mergers than one of the same mass ten times farther out. In simulations, the initial size of a GC strongly affects its present structure \citep{Kremer2019}, but GCs also expand as they age, so this is a guide and not a rate. Simulations that reproduce the sizes of Milky Way GCs \citep{Chatterjee2013,Kremer2020} can now be tested against the corrected sizes in early-type galaxies. Neutron star mergers in GCs depend on the same encounters, but are expected to be rare \citep{Ye2020}.

\textit{Euclid.} This work demonstrates that \euclid\ can measure the size gradient of GCs at 20\,Mpc. Earlier \euclid\ sizes of Fornax GCs followed the HST catalog overall \citep{Voggel2025}; the disagreement appears when sizes are compared as a function of $\Rg$. \euclid\ will measure sizes for GCs around many nearby galaxies, far beyond the HST fields. Fornax is a natural place to calibrate them, and there the HST catalog should not be the reference near galaxy centers. The remaining step is the \euclid\ PSF, which must be controlled to about 0.002\arcsec\ from tile to tile. \euclid\ can then follow the relation from galaxy cores into intracluster space, where it should flatten if GCs no longer feel the tide.

\section*{Acknowledgments}
This work has made use of the Euclid DR1 data from the {\it Euclid} mission of the European Space Agency (ESA), 2026, \url{https://doi.org/10.57780/esa-d079c51}. It is also based on observations made with the NASA/ESA Hubble Space Telescope, obtained from MAST at the Space Telescope Science Institute (programs GO-9401, GO-10217 and GO-10543), and on data from the ESA mission Gaia \citep{Gaia2023}. This research has made use of the VizieR catalogue access tool, CDS, Strasbourg, France. We thank J.~Anderson for making the STDPSF library public.

\medskip
\noindent\textit{Facilities:} Euclid (VIS), HST (ACS/WFC), Gaia.

\noindent\textit{Software:} Astropy \citep{Astropy2022}, photutils \citep{Bradley2020}, SciPy \citep{Virtanen2020}, NumPy \citep{Harris2020}, Matplotlib \citep{Hunter2007}.

\section*{Tool Use}
The measurements and figures were made with the Python packages listed above. We used the AI assistant Claude (Anthropic), under the direction of the authors, to write and run analysis code, to make the figures, to search the literature and check the references, and to draft and edit the text. The authors take full responsibility for the content of this paper.

\bibliographystyle{plainnat}
\bibliography{refs}

\begin{thebibliography}{43}
\providecommand{\natexlab}[1]{#1}
\providecommand{\url}[1]{\texttt{#1}}
\expandafter\ifx\csname urlstyle\endcsname\relax
  \providecommand{\doi}[1]{doi: #1}\else
  \providecommand{\doi}{doi: \begingroup \urlstyle{rm}\Url}\fi

\bibitem[{Anderson} and {King}(2006)]{Anderson2006}
J.~{Anderson} and I.~R. {King}.
\newblock {PSFs, Photometry, and Astrometry for the ACS/WFC}.
\newblock Instrument Science Report ACS 2006-01, STScI, 2006.

\bibitem[{Anderson} and {King}(2000)]{Anderson2000}
Jay {Anderson} and Ivan~R. {King}.
\newblock {Toward High-Precision Astrometry with WFPC2. I. Deriving an Accurate
  Point-Spread Function}.
\newblock \emph{PASP}, 112:\penalty0 1360, 2000.
\newblock \doi{10.1086/316632}.

\bibitem[{Antonini} and {Gieles}(2020)]{Antonini2020}
Fabio {Antonini} and Mark {Gieles}.
\newblock {Merger rate of black hole binaries from globular clusters:
  Theoretical error bars and comparison to gravitational wave data from
  GWTC-2}.
\newblock \emph{PhRvD}, 102:\penalty0 123016, 2020.
\newblock \doi{10.1103/PhysRevD.102.123016}.

\bibitem[{Astropy Collaboration} et~al.(2022){Astropy Collaboration},
  {Price-Whelan}, et~al.]{Astropy2022}
{Astropy Collaboration}, A.~M. {Price-Whelan}, et~al.
\newblock {The Astropy Project: Sustaining and Growing a Community-oriented
  Open-source Project and the Latest Major Release (v5.0) of the Core Package}.
\newblock \emph{ApJ}, 935:\penalty0 167, 2022.
\newblock \doi{10.3847/1538-4357/ac7c74}.

\bibitem[{Blakeslee} et~al.(2009){Blakeslee}, {Jord{\'a}n}, {Mei},
  et~al.]{Blakeslee2009}
John~P. {Blakeslee}, Andr{\'e}s {Jord{\'a}n}, Simona {Mei}, et~al.
\newblock {The ACS Fornax Cluster Survey. V. Measurement and Recalibration of
  Surface Brightness Fluctuations and a Precise Value of the Fornax-Virgo
  Relative Distance}.
\newblock \emph{ApJ}, 694:\penalty0 556, 2009.
\newblock \doi{10.1088/0004-637X/694/1/556}.

\bibitem[{Bradley} et~al.(2020){Bradley}, {Sip{\H{o}}cz}, {Robitaille},
  et~al.]{Bradley2020}
Larry {Bradley}, Brigitta {Sip{\H{o}}cz}, Thomas {Robitaille}, et~al.
\newblock {astropy/photutils}.
\newblock Zenodo, \doi{10.5281/zenodo.4044744}, 2020.

\bibitem[{Chatterjee} et~al.(2013){Chatterjee}, {Umbreit}, {Fregeau}, and
  {Rasio}]{Chatterjee2013}
Sourav {Chatterjee}, Stefan {Umbreit}, John~M. {Fregeau}, and Frederic~A.
  {Rasio}.
\newblock {Understanding the dynamical state of globular clusters:
  core-collapsed versus non-core-collapsed}.
\newblock \emph{MNRAS}, 429:\penalty0 2881, 2013.
\newblock \doi{10.1093/mnras/sts464}.

\bibitem[{Chatterjee} et~al.(2017){Chatterjee}, {Rodriguez}, and
  {Rasio}]{Chatterjee2017}
Sourav {Chatterjee}, Carl~L. {Rodriguez}, and Frederic~A. {Rasio}.
\newblock {Binary Black Holes in Dense Star Clusters: Exploring the Theoretical
  Uncertainties}.
\newblock \emph{ApJ}, 834:\penalty0 68, 2017.
\newblock \doi{10.3847/1538-4357/834/1/68}.

\bibitem[{Euclid Collaboration} et~al.(2025{\natexlab{a}}){Euclid
  Collaboration}, {Mellier}, et~al.]{Mellier2025}
{Euclid Collaboration}, Y.~{Mellier}, et~al.
\newblock {Euclid. I. Overview of the Euclid mission}.
\newblock \emph{A\&A}, 697:\penalty0 A1, 2025{\natexlab{a}}.
\newblock \doi{10.1051/0004-6361/202450810}.

\bibitem[{Euclid Collaboration} et~al.(2025{\natexlab{b}}){Euclid
  Collaboration}, {Voggel}, et~al.]{Voggel2025}
{Euclid Collaboration}, K.~A. {Voggel}, et~al.
\newblock {Euclid preparation. LVIII. Detecting extragalactic globular clusters
  in the Euclid survey}.
\newblock \emph{A\&A}, 693:\penalty0 A251, 2025{\natexlab{b}}.
\newblock \doi{10.1051/0004-6361/202450851}.

\bibitem[{Euclid Collaboration} et~al.(2026{\natexlab{a}}){Euclid
  Collaboration}, {Aussel}, et~al.]{Aussel2026}
{Euclid Collaboration}, H.~{Aussel}, et~al.
\newblock {Euclid First Data Release 1 (DR1) -- Data release overview}.
\newblock \emph{arXiv:2611.16510}, 2026{\natexlab{a}}.

\bibitem[{Euclid Collaboration} et~al.(2026{\natexlab{b}}){Euclid
  Collaboration}, {McCracken}, {Benson}, et~al.]{McCracken2026}
{Euclid Collaboration}, H.~J. {McCracken}, K.~{Benson}, et~al.
\newblock {Euclid Data Release 1 (DR1): VIS processing and data products}.
\newblock \emph{arXiv:2611.15890}, 2026{\natexlab{b}}.

\bibitem[{Euclid Collaboration} et~al.(2026{\natexlab{c}}){Euclid
  Collaboration}, {Tereno}, {Dinis}, et~al.]{Tereno2026}
{Euclid Collaboration}, I.~{Tereno}, J.~{Dinis}, et~al.
\newblock {Euclid Data Release 1 (DR1). The Euclid surveys at DR1}.
\newblock \emph{arXiv:2611.17040}, 2026{\natexlab{c}}.

\bibitem[{European Space Agency} and {Euclid Consortium}(2026)]{EuclidDR1}
{European Space Agency} and {Euclid Consortium}.
\newblock {Euclid Data Release (DR1)}.
\newblock \doi{10.57780/esa-d079c51}, 2026.

\bibitem[{Gaia Collaboration} et~al.(2023){Gaia Collaboration}, {Vallenari},
  et~al.]{Gaia2023}
{Gaia Collaboration}, A.~{Vallenari}, et~al.
\newblock {Gaia Data Release 3. Summary of the content and survey properties}.
\newblock \emph{A\&A}, 674:\penalty0 A1, 2023.
\newblock \doi{10.1051/0004-6361/202243940}.

\bibitem[{Gieles} et~al.(2011){Gieles}, {Heggie}, and {Zhao}]{Gieles2011}
Mark {Gieles}, Douglas~C. {Heggie}, and Hongsheng {Zhao}.
\newblock {The life cycle of star clusters in a tidal field}.
\newblock \emph{MNRAS}, 413:\penalty0 2509, 2011.
\newblock \doi{10.1111/j.1365-2966.2011.18320.x}.

\bibitem[{Harris} et~al.(2020){Harris}, {Millman}, {van der Walt},
  et~al.]{Harris2020}
Charles~R. {Harris}, K.~Jarrod {Millman}, St{\'e}fan~J. {van der Walt}, et~al.
\newblock {Array programming with NumPy}.
\newblock \emph{Nature}, 585:\penalty0 357, 2020.
\newblock \doi{10.1038/s41586-020-2649-2}.

\bibitem[{Harris}(2009)]{Harris2009}
William~E. {Harris}.
\newblock {Globular Cluster Systems in Giant Ellipticals: The Mass/Metallicity
  Relation}.
\newblock \emph{ApJ}, 699:\penalty0 254, 2009.
\newblock \doi{10.1088/0004-637X/699/1/254}.

\bibitem[{Hong} et~al.(2018){Hong}, {Vesperini}, {Askar}, et~al.]{Hong2018}
Jongsuk {Hong}, Enrico {Vesperini}, Abbas {Askar}, et~al.
\newblock {Binary black hole mergers from globular clusters: the impact of
  globular cluster properties}.
\newblock \emph{MNRAS}, 480:\penalty0 5645, 2018.
\newblock \doi{10.1093/mnras/sty2211}.

\bibitem[{Hunter}(2007)]{Hunter2007}
J.~D. {Hunter}.
\newblock {Matplotlib: A 2D Graphics Environment}.
\newblock \emph{Computing in Science and Engineering}, 9:\penalty0 90, 2007.
\newblock \doi{10.1109/MCSE.2007.55}.

\bibitem[{Jord{\'a}n} et~al.(2005){Jord{\'a}n}, {C{\^o}t{\'e}}, {Blakeslee},
  et~al.]{Jordan2005}
Andr{\'e}s {Jord{\'a}n}, Patrick {C{\^o}t{\'e}}, John~P. {Blakeslee}, et~al.
\newblock {The ACS Virgo Cluster Survey. X. Half-Light Radii of Globular
  Clusters in Early-Type Galaxies: Environmental Dependencies and a Standard
  Ruler for Distance Estimation}.
\newblock \emph{ApJ}, 634:\penalty0 1002, 2005.
\newblock \doi{10.1086/497092}.

\bibitem[{Jord{\'a}n} et~al.(2007){Jord{\'a}n}, {Blakeslee}, {C{\^o}t{\'e}},
  et~al.]{Jordan2007}
Andr{\'e}s {Jord{\'a}n}, John~P. {Blakeslee}, Patrick {C{\^o}t{\'e}}, et~al.
\newblock {The ACS Fornax Cluster Survey. I. Introduction to the Survey and
  Data Reduction Procedures}.
\newblock \emph{ApJS}, 169:\penalty0 213, 2007.
\newblock \doi{10.1086/512778}.

\bibitem[{Jord{\'a}n} et~al.(2009){Jord{\'a}n}, {Peng}, {Blakeslee},
  et~al.]{Jordan2009}
Andr{\'e}s {Jord{\'a}n}, Eric~W. {Peng}, John~P. {Blakeslee}, et~al.
\newblock {The ACS Virgo Cluster Survey XVI. Selection Procedure and Catalogs
  of Globular Cluster Candidates}.
\newblock \emph{ApJS}, 180:\penalty0 54, 2009.
\newblock \doi{10.1088/0067-0049/180/1/54}.

\bibitem[{Jord{\'a}n} et~al.(2015){Jord{\'a}n}, {Peng}, {Blakeslee},
  et~al.]{Jordan2015}
Andr{\'e}s {Jord{\'a}n}, Eric~W. {Peng}, John~P. {Blakeslee}, et~al.
\newblock {The ACS Fornax Cluster Survey. XI. A Catalog of Globular Cluster
  Candidates}.
\newblock \emph{ApJS}, 221:\penalty0 13, 2015.
\newblock \doi{10.1088/0067-0049/221/1/13}.

\bibitem[{Kim} et~al.(2006){Kim}, {Kim}, {Fabbiano}, et~al.]{Kim2006}
E.~{Kim}, D.-W. {Kim}, G.~{Fabbiano}, et~al.
\newblock {Low-Mass X-Ray Binaries in Six Elliptical Galaxies: Connection to
  Globular Clusters}.
\newblock \emph{ApJ}, 647:\penalty0 276, 2006.
\newblock \doi{10.1086/505261}.

\bibitem[{King}(1962)]{King1962}
I.~{King}.
\newblock {The structure of star clusters. I. An Empirical Density Law}.
\newblock \emph{AJ}, 67:\penalty0 471, 1962.
\newblock \doi{10.1086/108756}.

\bibitem[{Kremer} et~al.(2019){Kremer}, {Chatterjee}, {Ye}, et~al.]{Kremer2019}
Kyle {Kremer}, Sourav {Chatterjee}, Claire~S. {Ye}, et~al.
\newblock {How Initial Size Governs Core Collapse in Globular Clusters}.
\newblock \emph{ApJ}, 871:\penalty0 38, 2019.
\newblock \doi{10.3847/1538-4357/aaf646}.

\bibitem[{Kremer} et~al.(2020){Kremer}, {Ye}, {Rui}, et~al.]{Kremer2020}
Kyle {Kremer}, Claire~S. {Ye}, Nicholas~Z. {Rui}, et~al.
\newblock {Modeling Dense Star Clusters in the Milky Way and Beyond with the
  CMC Cluster Catalog}.
\newblock \emph{ApJS}, 247:\penalty0 48, 2020.
\newblock \doi{10.3847/1538-4365/ab7919}.

\bibitem[{Kundu} et~al.(2007){Kundu}, {Maccarone}, and {Zepf}]{Kundu2007}
Arunav {Kundu}, Thomas~J. {Maccarone}, and Stephen~E. {Zepf}.
\newblock {Probing the Formation of Low-Mass X-Ray Binaries in Globular
  Clusters and the Field}.
\newblock \emph{ApJ}, 662:\penalty0 525, 2007.
\newblock \doi{10.1086/518021}.

\bibitem[{Madrid} et~al.(2009){Madrid}, {Harris}, {Blakeslee},
  et~al.]{Madrid2009}
Juan~P. {Madrid}, William~E. {Harris}, John~P. {Blakeslee}, et~al.
\newblock {Structural Parameters of the Messier 87 Globular Clusters}.
\newblock \emph{ApJ}, 705:\penalty0 237, 2009.
\newblock \doi{10.1088/0004-637X/705/1/237}.

\bibitem[{Madrid} et~al.(2012){Madrid}, {Hurley}, and {Sippel}]{Madrid2012}
Juan~P. {Madrid}, Jarrod~R. {Hurley}, and Anna~C. {Sippel}.
\newblock {The Size Scale of Star Clusters}.
\newblock \emph{ApJ}, 756:\penalty0 167, 2012.
\newblock \doi{10.1088/0004-637X/756/2/167}.

\bibitem[{Masters} et~al.(2010){Masters}, {Jord{\'a}n}, {C{\^o}t{\'e}},
  et~al.]{Masters2010}
Karen~L. {Masters}, Andr{\'e}s {Jord{\'a}n}, Patrick {C{\^o}t{\'e}}, et~al.
\newblock {The Advanced Camera for Surveys Fornax Cluster Survey. VII.
  Half-light Radii of Globular Clusters in Early-type Galaxies}.
\newblock \emph{ApJ}, 715:\penalty0 1419, 2010.
\newblock \doi{10.1088/0004-637X/715/2/1419}.

\bibitem[{Peng} et~al.(2009){Peng}, {Jord{\'a}n}, {Blakeslee},
  et~al.]{Peng2009}
Eric~W. {Peng}, Andr{\'e}s {Jord{\'a}n}, John~P. {Blakeslee}, et~al.
\newblock {The Color-Magnitude Relation for Metal-Poor Globular Clusters in
  M87: Confirmation from Deep HST/ACS Imaging}.
\newblock \emph{ApJ}, 703:\penalty0 42, 2009.
\newblock \doi{10.1088/0004-637X/703/1/42}.

\bibitem[{Pooley} et~al.(2003){Pooley}, {Lewin}, {Anderson},
  et~al.]{Pooley2003}
David {Pooley}, Walter H.~G. {Lewin}, Scott~F. {Anderson}, et~al.
\newblock {Dynamical Formation of Close Binary Systems in Globular Clusters}.
\newblock \emph{ApJL}, 591:\penalty0 L131, 2003.
\newblock \doi{10.1086/377074}.

\bibitem[{Puzia} et~al.(2014){Puzia}, {Paolillo}, {Goudfrooij},
  et~al.]{Puzia2014}
Thomas~H. {Puzia}, Maurizio {Paolillo}, Paul {Goudfrooij}, et~al.
\newblock {Wide-field Hubble Space Telescope Observations of the Globular
  Cluster System in NGC 1399}.
\newblock \emph{ApJ}, 786:\penalty0 78, 2014.
\newblock \doi{10.1088/0004-637X/786/2/78}.

\bibitem[{Riccio} et~al.(2022){Riccio}, {Paolillo}, {Cantiello},
  et~al.]{Riccio2022}
G.~{Riccio}, M.~{Paolillo}, M.~{Cantiello}, et~al.
\newblock {Properties of intra-cluster low-mass X-ray binaries in Fornax
  globular clusters}.
\newblock \emph{A\&A}, 664:\penalty0 A41, 2022.
\newblock \doi{10.1051/0004-6361/202142894}.

\bibitem[{Rodriguez} et~al.(2016){Rodriguez}, {Chatterjee}, and
  {Rasio}]{Rodriguez2016}
Carl~L. {Rodriguez}, Sourav {Chatterjee}, and Frederic~A. {Rasio}.
\newblock {Binary black hole mergers from globular clusters: Masses, merger
  rates, and the impact of stellar evolution}.
\newblock \emph{PhRvD}, 93:\penalty0 084029, 2016.
\newblock \doi{10.1103/PhysRevD.93.084029}.

\bibitem[{Sivakoff} et~al.(2007){Sivakoff}, {Jord{\'a}n}, {Sarazin},
  et~al.]{Sivakoff2007}
Gregory~R. {Sivakoff}, Andr{\'e}s {Jord{\'a}n}, Craig~L. {Sarazin}, et~al.
\newblock {The Low-Mass X-Ray Binary and Globular Cluster Connection in Virgo
  Cluster Early-Type Galaxies: Optical Properties}.
\newblock \emph{ApJ}, 660:\penalty0 1246, 2007.
\newblock \doi{10.1086/513094}.

\bibitem[{van den Bergh} et~al.(1991){van den Bergh}, {Morbey}, and
  {Pazder}]{vandenBergh1991}
Sidney {van den Bergh}, C.~{Morbey}, and J.~{Pazder}.
\newblock {Diameters of Galactic Globular Clusters}.
\newblock \emph{ApJ}, 375:\penalty0 594, 1991.
\newblock \doi{10.1086/170220}.

\bibitem[{Verbunt} and {Hut}(1987)]{Verbunt1987}
F.~{Verbunt} and P.~{Hut}.
\newblock {The Globular Cluster Population of X-Ray Binaries}.
\newblock In D.~J. {Helfand} and J.-H. {Huang}, editors, \emph{The Origin and
  Evolution of Neutron Stars}, volume 125 of \emph{IAU Symposium}, page 187,
  1987.

\bibitem[{Virtanen} et~al.(2020){Virtanen}, {Gommers}, {Oliphant},
  et~al.]{Virtanen2020}
Pauli {Virtanen}, Ralf {Gommers}, Travis~E. {Oliphant}, et~al.
\newblock {SciPy 1.0: Fundamental Algorithms for Scientific Computing in
  Python}.
\newblock \emph{Nature Methods}, 17:\penalty0 261, 2020.
\newblock \doi{10.1038/s41592-019-0686-2}.

\bibitem[{Webb} et~al.(2016){Webb}, {Sills}, {Harris}, et~al.]{Webb2016}
Jeremy~J. {Webb}, Alison {Sills}, William~E. {Harris}, et~al.
\newblock {Globular cluster scale sizes in giant galaxies: orbital anisotropy
  and tidally underfilling clusters in M87, NGC 1399 and NGC 5128}.
\newblock \emph{MNRAS}, 460:\penalty0 2129, 2016.
\newblock \doi{10.1093/mnras/stw1115}.

\bibitem[{Ye} et~al.(2020){Ye}, {Fong}, {Kremer}, et~al.]{Ye2020}
Claire~S. {Ye}, Wen-fai {Fong}, Kyle {Kremer}, et~al.
\newblock {On the Rate of Neutron Star Binary Mergers from Globular Clusters}.
\newblock \emph{ApJL}, 888:\penalty0 L10, 2020.
\newblock \doi{10.3847/2041-8213/ab5dc5}.

\end{thebibliography}

\appendix
\setcounter{table}{0}
\setcounter{figure}{0}
\renewcommand{\thetable}{A\arabic{table}}
\renewcommand{\thefigure}{A\arabic{figure}}
\renewcommand{\theHtable}{A\arabic{table}}
\renewcommand{\theHfigure}{A\arabic{figure}}
\section{Slopes of individual galaxies} \label{sec:app}
Table~\ref{tab:all} lists all 48 galaxies with at least 40 fitted GCs.

{\footnotesize
\begin{longtable}{llccccc}
\caption{Size-gradient slope $b$ of each galaxy.}\label{tab:all}\\
\toprule
Galaxy cluster & Galaxy & $N_{\rm GC}$ & Published catalog & HST, this work & HST/catalog & \euclid \\
\midrule
\endfirsthead
\multicolumn{7}{l}{\tablename\ \thetable\ (continued)}\\
\toprule
Galaxy cluster & Galaxy & $N_{\rm GC}$ & Published catalog & HST, this work & HST/catalog & \euclid \\
\midrule
\endhead
\bottomrule
\endfoot
Fornax & NGC 1399 & 583 & $-0.006\pm0.023$ & $0.075\pm0.022$ & $0.080\pm0.012$ & $0.055\pm0.028$ \\
Fornax & FCC 167 & 223 & $0.090\pm0.032$ & $0.184\pm0.033$ & $0.093\pm0.026$ & $0.164\pm0.037$ \\
Fornax & FCC 21 & 201 & $0.118\pm0.041$ & $0.183\pm0.054$ & $0.065\pm0.038$ & $\cdots$ \\
Fornax & FCC 219 & 189 & $0.074\pm0.035$ & $0.198\pm0.050$ & $0.124\pm0.030$ & $0.219\pm0.055$ \\
Fornax & FCC 184 & 176 & $0.105\pm0.048$ & $0.233\pm0.055$ & $0.129\pm0.034$ & $0.336\pm0.072$ \\
Fornax & FCC 276 & 172 & $0.041\pm0.033$ & $0.155\pm0.040$ & $0.114\pm0.017$ & $\cdots$ \\
Fornax & FCC 147 & 156 & $0.058\pm0.039$ & $0.174\pm0.033$ & $0.116\pm0.020$ & $0.154\pm0.041$ \\
Fornax & FCC 47 & 137 & $0.038\pm0.026$ & $0.124\pm0.029$ & $0.086\pm0.016$ & $0.243\pm0.042$ \\
Fornax & FCC 83 & 123 & $0.086\pm0.029$ & $0.163\pm0.031$ & $0.077\pm0.016$ & $0.277\pm0.048$ \\
Fornax & FCC 202* & 104 & $-0.126\pm0.051$ & $-0.121\pm0.046$ & $0.006\pm0.033$ & $-0.049\pm0.043$ \\
Fornax & FCC 63 & 99 & $0.092\pm0.042$ & $0.163\pm0.048$ & $0.071\pm0.018$ & $\cdots$ \\
Fornax & NGC 1340 & 92 & $0.035\pm0.050$ & $0.131\pm0.057$ & $0.096\pm0.033$ & $\cdots$ \\
Fornax & FCC 249 & 71 & $0.013\pm0.059$ & $0.063\pm0.051$ & $0.049\pm0.027$ & $0.085\pm0.072$ \\
Fornax & IC 2006 & 66 & $0.122\pm0.042$ & $0.275\pm0.052$ & $0.153\pm0.035$ & $\cdots$ \\
Fornax & FCC 190 & 63 & $0.069\pm0.049$ & $0.128\pm0.053$ & $0.058\pm0.017$ & $0.200\pm0.059$ \\
Fornax & FCC 255 & 40 & $0.042\pm0.059$ & $0.091\pm0.056$ & $0.048\pm0.020$ & $\cdots$ \\
Virgo & VCC 1316 & 1074 & $0.062\pm0.017$ & $0.136\pm0.020$ & $0.074\pm0.013$ & $\cdots$ \\
Virgo & VCC 1978 & 475 & $0.026\pm0.026$ & $0.082\pm0.030$ & $0.056\pm0.013$ & $\cdots$ \\
Virgo & VCC 1226 & 451 & $0.026\pm0.029$ & $0.094\pm0.032$ & $0.067\pm0.015$ & $\cdots$ \\
Virgo & VCC 731 & 367 & $0.046\pm0.025$ & $0.150\pm0.030$ & $0.104\pm0.015$ & $\cdots$ \\
Virgo & VCC 763 & 270 & $0.111\pm0.033$ & $0.203\pm0.038$ & $0.092\pm0.016$ & $\cdots$ \\
Virgo & VCC 1632 & 267 & $0.112\pm0.027$ & $0.213\pm0.032$ & $0.101\pm0.016$ & $\cdots$ \\
Virgo & VCC 798 & 216 & $0.077\pm0.036$ & $0.157\pm0.043$ & $0.080\pm0.020$ & $\cdots$ \\
Virgo & VCC 1903 & 208 & $0.103\pm0.027$ & $0.181\pm0.029$ & $0.078\pm0.012$ & $\cdots$ \\
Virgo & VCC 881 & 187 & $0.017\pm0.039$ & $0.067\pm0.041$ & $0.050\pm0.019$ & $\cdots$ \\
Virgo & VCC 1231 & 148 & $0.097\pm0.030$ & $0.164\pm0.036$ & $0.067\pm0.018$ & $\cdots$ \\
Virgo & VCC 1535 & 142 & $0.180\pm0.040$ & $0.289\pm0.050$ & $0.108\pm0.025$ & $\cdots$ \\
Virgo & VCC 2000 & 128 & $0.118\pm0.036$ & $0.155\pm0.032$ & $0.037\pm0.025$ & $\cdots$ \\
Virgo & VCC 1199* & 116 & $-0.070\pm0.059$ & $-0.018\pm0.047$ & $0.052\pm0.022$ & $\cdots$ \\
Virgo & VCC 1192* & 114 & $-0.098\pm0.050$ & $-0.094\pm0.058$ & $0.004\pm0.020$ & $\cdots$ \\
Virgo & VCC 369 & 114 & $0.262\pm0.049$ & $0.333\pm0.050$ & $0.070\pm0.025$ & $\cdots$ \\
Virgo & VCC 1062 & 106 & $0.105\pm0.052$ & $0.149\pm0.057$ & $0.044\pm0.014$ & $\cdots$ \\
Virgo & VCC 685 & 99 & $0.008\pm0.038$ & $0.071\pm0.041$ & $0.063\pm0.016$ & $\cdots$ \\
Virgo & VCC 1030 & 93 & $0.178\pm0.046$ & $0.259\pm0.057$ & $0.081\pm0.026$ & $\cdots$ \\
Virgo & VCC 1154 & 92 & $0.047\pm0.062$ & $0.114\pm0.072$ & $0.067\pm0.025$ & $\cdots$ \\
Virgo & VCC 1327* & 92 & $-0.039\pm0.098$ & $-0.055\pm0.131$ & $-0.016\pm0.052$ & $\cdots$ \\
Virgo & VCC 1297* & 90 & $-0.004\pm0.056$ & $0.015\pm0.066$ & $0.020\pm0.037$ & $\cdots$ \\
Virgo & VCC 759 & 85 & $0.050\pm0.057$ & $0.180\pm0.084$ & $0.130\pm0.086$ & $\cdots$ \\
Virgo & VCC 1664 & 81 & $0.119\pm0.041$ & $0.156\pm0.051$ & $0.036\pm0.024$ & $\cdots$ \\
Virgo & VCC 1279 & 68 & $0.121\pm0.042$ & $0.227\pm0.056$ & $0.107\pm0.032$ & $\cdots$ \\
Virgo & VCC 1692 & 67 & $0.048\pm0.049$ & $0.047\pm0.055$ & $-0.000\pm0.020$ & $\cdots$ \\
Virgo & VCC 1242 & 58 & $0.082\pm0.062$ & $0.121\pm0.065$ & $0.039\pm0.024$ & $\cdots$ \\
Virgo & VCC 698 & 54 & $0.051\pm0.065$ & $0.103\pm0.062$ & $0.052\pm0.031$ & $\cdots$ \\
Virgo & VCC 2095 & 53 & $0.039\pm0.054$ & $0.117\pm0.059$ & $0.078\pm0.024$ & $\cdots$ \\
Virgo & VCC 1938 & 49 & $0.108\pm0.073$ & $0.165\pm0.106$ & $0.056\pm0.050$ & $\cdots$ \\
Virgo & VCC 1178 & 47 & $0.204\pm0.055$ & $0.313\pm0.074$ & $0.109\pm0.026$ & $\cdots$ \\
Virgo & VCC 2092 & 46 & $0.097\pm0.067$ & $0.151\pm0.089$ & $0.054\pm0.047$ & $\cdots$ \\
Virgo & VCC 944 & 44 & $0.116\pm0.128$ & $0.132\pm0.170$ & $0.015\pm0.048$ & $\cdots$ \\
\end{longtable}
\noindent Errors are from 1000 bootstrap resamplings. An asterisk marks galaxies whose GCs belong mostly to a giant neighbor; they are excluded from Table~\ref{tab:slopes}.\par}
\end{document}